\documentclass[
superscriptaddress,
reprint,
prb,
amsmath,
nofootinbib,  
amssymb,
bibnotes
]{revtex4-2}
  
\usepackage{booktabs}

 \newcommand{\bcen}{\begin{center}}
 \newcommand{\ecen}{\end{center}}
 \newcommand{\btab}{\begin{tabular}}
 \newcommand{\etab}{\end{tabular}}
 \newcommand{\bdes}{\begin{description}}
 \newcommand{\edes}{\end{description}}

 \newcommand{\beq}{\begin{equation}}
 \newcommand{\eeq}{\end{equation}}
 \newcommand{\bea}{\begin{eqnarray}}
 \newcommand{\eea}{\end{eqnarray}}

 \newcommand{\bary}{\begin{array}}
 \newcommand{\eary}{\end{array}}
 \newcommand{\benum}{\begin{enumerate}}
 \newcommand{\eenum}{\end{enumerate}}
 \newcommand{\bitem}{\begin{itemize}}
 \newcommand{\eitem}{\end{itemize}}

\newcommand{\oibook}[1]{}

\newcommand{\eqnref}[1]{Eq.~(\ref{#1})}
\newcommand{\figref}[1]{Fig.~\ref{#1}}
\newcommand{\sfigref}[2]{Fig.~\hyperref[#1]{\ref{#1}#2}}

\newcommand{\dontshowthis}[1]{{ }}

\usepackage{marginnote}
\usepackage{slashed}
\usepackage{graphicx, color, soul}
\usepackage{float}

\usepackage[breaklinks, colorlinks, citecolor=NavyBlue,linkcolor=NavyBlue,urlcolor=NavyBlue]{hyperref}

\usepackage{cancel}
\usepackage{float}
\usepackage{physics}
\usepackage[usenames,dvipsnames, pdftex]{xcolor}
\usepackage{mathtools}
 \usepackage{mathrsfs}
 \usepackage{amssymb} 
 \usepackage{marvosym}
 \usepackage{pifont}
 \usepackage{mathbbol}
 \usepackage{wrapfig}
 \usepackage{upgreek}
 \usepackage{bbm}
 \usepackage{yfonts}
 \usepackage{xspace}
 \usepackage{lineno}
 \usepackage{tikz}
\usepackage[most]{tcolorbox}
\usepackage{pgfplots}
\usepackage[mathscr]{eucal}
\usepackage{float}

\usepackage[sep=5pt, offset=1.25em]{simpler-wick}

\newcommand{\smsec}[1]{{supplemental material}}

\ifdefined\makeSM
\else
\include{\jobname_SM.aux}
\fi

\newcommand{\IISc}{Centre for Condensed Matter Theory, Physics Department, Indian Institute of Science, Bengaluru 560012, India}
\newcommand{\IISERTVM}{School of Physics, Indian Institute of Science Education and Research Thiruvananthapuram, 695551, India}
\begin{document}
\title{Transformer-based Autoregressive Solver for the Hubbard Model at Finite Temperatures}
\author{Hiranmay Das}\email{hiranmayd@iisc.ac.in}
\affiliation{\IISc}
\author{Amal Medhi}\email{amedhi@iisertvm.ac.in}
\affiliation{\IISERTVM}
\author{Vijay B.~Shenoy}\email{shenoy@iisc.ac.in}
\affiliation{\IISc}
\begin{abstract}

We develop a transformer-based autoregressive model for simulating strongly correlated fermions at finite temperatures. Using an imaginary time formulation of the Hubbard model with discrete auxiliary fields, we use free energy minimization to train the model to sample the configurations of these auxiliary fields.  We show that there are optimal tokenization and embedding schemes that greatly enhance the model's training performance. We use these strategies to obtain close agreement between observable predictions from the model and exact diagonalization results on small lattices, establishing a framework for autoregressive transformer architectures to study strongly correlated fermionic systems.
\end{abstract}

\maketitle

\section{Introduction}\label{sec:Intro}
Numerical methods for solving a variety of physics problems rely on the sampling of discrete fields based on an appropriate probability distribution. For more than seventy years, physicists have extensively used Markov chain Monte Carlo (MCMC) methods~\cite{Metropolis1953, Hastings1970, Sokal1997, Newman1999, Landau2014} for this purpose. Recent advancements in autoregressive transformer-based large language model (LLM) architectures~\cite{vaswani2017attention,brown2020language} offer a novel method to sample discrete fields by \emph{learning} the desired probability distribution. These models likely provide two major advantages over the traditional Monte Carlo approaches: zero autocorrelations between the consecutively generated configurations, and access to the explicit probability distribution corresponding to these configurations. Thus, these methods are gaining popularity for addressing condensed matter problems such as spin glasses where the traditional Monte Carlo methods struggle~\cite{wu2019solving,mcnaughton2020boosting}. In this paper, we develop a transformer-based autoregressive model for sampling the auxiliary field configurations that arise in the imaginary time formulation of the partition function of the Hubbard model at half filling.

Utilizing machine learning tools to solve quantum condensed matter problems at zero temperature has enjoyed a lot of attention since the seminal work of Carleo and Troyer~\cite{carleo2017solving}. Machine learning methods under the umbrella term `neural quantum states' (NQS) have been successfully applied to obtain the ground-state wavefunctions of many condensed matter problems including frustrated spin systems and strongly correlated electronic systems~\cite{choo2019two,nomura2021dirac,lange2024architectures,cai2018approximating,liang2018solving,szabo2020neural,nomura2017restricted,luo2019backflow,roth2023high,viteritti2023transformer,chen2024empowering,moreno2022fermionic,cassella2023discovering, Gu2026Hubbard, Sharma2025Comparing, Karthik2024CRBM, Choo2018Symmetries, Luo2021GaugeEquivariant, Luo2023GaugeInvariant}. 
Advantages of these methods over tensor networks include the ability to represent wavefunctions with volume law entanglement~\cite{deng2017quantum,gao2017efficient,levine2019quantum} and easy generalization to higher dimensions owing to which neural quantum states for solving quantum problems at zero temperature have become well developed~\cite{lange2024architectures, Medvidovic2024NQS, carleo2019netket,vicentini2022netket}. 


The application of machine learning tools, however, to finite-temperature quantum problems is relatively recent~\cite{lange2024architectures,nomura2021purifying,liu2021solving} and not as widely used as NQS. The existing finite-temperature works fall mainly into two categories: density matrix estimation using neural networks~\cite{torlai2018latent,nomura2021purifying}, and variational free energy minimization using neural network ansatz~\cite{wu2019solving,liu2021solving,hibatallah2021variational,xie2023deep}. The latter method is much more popular and requires an explicit probability distribution for calculating the entropic contribution to the variational free energy. The two most popular generative models that give an explicit probability density along with sampling are normalizing flows (used for continuous variables) and autoregressive models (used for discrete variables). The former has been extensively used for solving the Fermi-Hubbard model~\cite{rodekamp2022mitigating,schuh2025simulating,schuh2026tackling} and other field-theoretic problems~\cite{albergo2019flow} by sampling the continuous auxiliary field configurations. On the other hand, autoregressive models have been used for solving quantum spin systems with a discrete configuration space at finite temperature~\cite{nys2024realtime, kumar2025autoregressive, liu2021solving, shi2021worldline}, suggesting their possible application for studying the Hubbard model at finite temperature. In this paper, we study the Hubbard model at finite temperature using autoregressive transformers to sample the discrete auxiliary spin configurations. We show that model architecture significantly affects the training and convergence, and propose a physically motivated architecture. We show that the observables calculated using the proposed model match the exact diagonalization (ED) results remarkably well for small lattice sizes.
\section{Model}\label{sec:Model}
\begin{figure*}
    \centering
    \includegraphics[width=\linewidth]{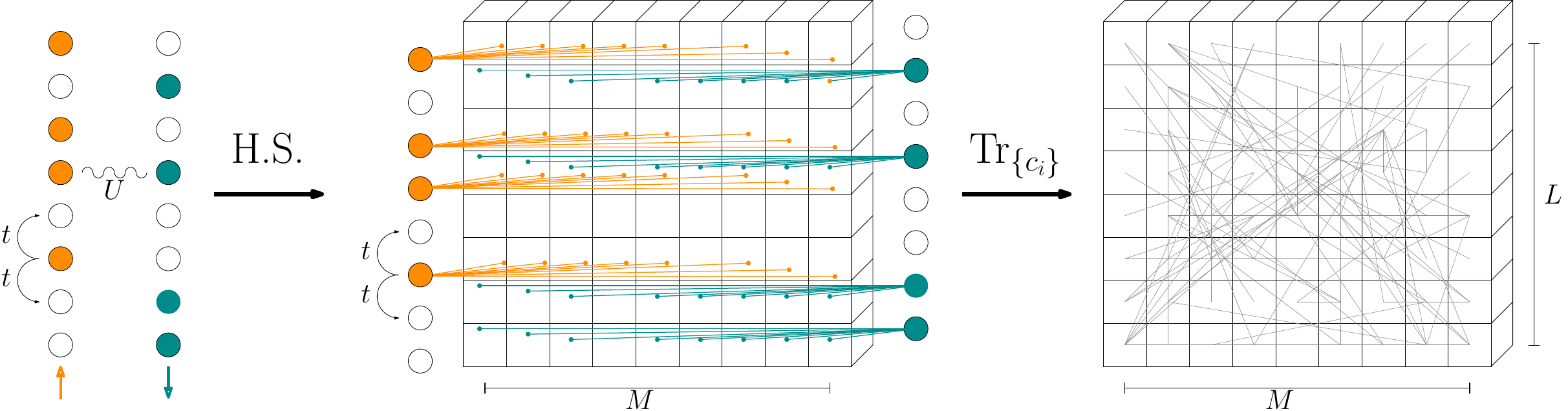}
    \caption{Schematic diagram of the Hubbard-Stratonovich transformation used to introduce the auxiliary fields (cubic blocks) coupled to noninteracting fermions. The onsite interaction $U$ between up and down spins is shown using a wavy line, the hopping $t$ is shown using semicircular arcs, and the coupling between the fermions and the auxiliary spins is shown using orange or dark cyan lines depending on the spin of the electrons. Tracing out the electrons results in a complex interaction between the auxiliary spins (indicated by the gray lines in the right panel). Here $L$ is the number of lattice sites and $M$ is the number of imaginary time slices.}
    \label{fig:hubstrat}
\end{figure*}
We work with the Hubbard chain \cite{Hubbard1963, Gutzwiller1963, Essler2005, Arovas2022, Qin2022, Esslinger2010,Mazurenko2017} with periodic boundary conditions, described by the Hamiltonian 
    \begin{equation}
        H = -t\sum_{i\sigma} \left(c_{i\sigma}^\dagger c_{i+1,\sigma} + \text{h.c.}\right) + \sum_{i} Un_{i\uparrow} n_{i\downarrow} - \mu\sum_{i\sigma}n_{i\sigma},
    \end{equation}
where $c_{i\sigma}^\dagger$ is the creation operator of the fermions with spin $\sigma$ at site $i$, $t$ is the hopping between nearest neighbors, and the onsite repulsive interaction strength is $U$. The chemical potential $\mu$ is chosen to be $U/2$ to ensure half filling, where particle-hole symmetry is present. At half filling, a popular numerical method for solving the Hubbard model at finite temperature $T = 1/\beta$ is determinantal quantum Monte Carlo (DQMC)~\cite{Blankenbecler1981, Hirsch1985, ScalapinoSugar1981, Santos2003, Gubernatis2016, Becca2017}, where the hopping part $\mathcal{K} = -t\sum_{i\sigma} (c_{i\sigma}^\dagger c_{i+1,\sigma} + \text{h.c.})$ and the remaining part $\mathcal{V} = \sum_{i} Un_{i\uparrow} n_{i\downarrow} - \mu\sum_{i\sigma}n_{i\sigma}$ of the Hamiltonian are separated using the Suzuki-Trotter decomposition~\cite{suzuki1986quantum}
\begin{equation}
    \rho = e^{-\beta (\mathcal{K} + \mathcal{V})} = \prod_{l=1}^M \left(e^{-\Delta\tau \mathcal{K}}e^{-\Delta\tau \mathcal{V}}\right) + \mathcal{O}(\Delta\tau),
\end{equation}
with $\beta = M\Delta\tau$, extending the one-dimensional system to an artificial two-dimensional system. The interacting fermionic system (described by $\mathcal{V}$) is then mapped to a system of noninteracting fermions coupled to auxiliary fields $s_i(l)$ ($i$ and $l$ are spatial and temporal labels, respectively) introduced via the Hubbard-Stratonovich transformation (see \figref{fig:hubstrat})~\cite{Hirsch1985, Santos2003}. These noninteracting fermions are then traced out, resulting in an effective interaction between the auxiliary fields. So, the original partition function $Z$ of the fermionic system is rewritten entirely in terms of the auxiliary spins $s_i(l)$ as 
    \begin{equation}
    Z = \frac{1}{2^{LM}}\Tr_{\{s\}} \prod_{\sigma=\{\uparrow,\downarrow\}}
        \det\left[\mathbb{I} + B_M^\sigma B_{M-1}^\sigma\cdots B_1^\sigma\right],
    \end{equation}
where $B_l^\sigma = \exp(-\Delta\tau K)\exp(-\Delta\tau V_l^\sigma(s_i(l)))$, with $K$ being the hopping matrix of the noninteracting fermions. The other term 
\begin{equation}
    V_i^\sigma(s_i(l)) = \frac{1}{\Delta \tau}\lambda \sigma s_i(l) -\left( \mu - \frac{U}{2}\right)
\end{equation}
contains the auxiliary spins $s_i(l)$ indexed by the spatial label $i$ and temporal label $l$. The quantity $\lambda$ is related to the interaction strength $U$ by 
\begin{equation}
    \cosh(\lambda) = e^{U\Delta\tau/2}.
\end{equation}
At half filling on a bipartite lattice, the product of the determinants is guaranteed to be non-negative for any auxiliary spin configuration $\{s_i(l)\}$ and thus we can interpret the term
\begin{equation}
    W = \frac{1}{2^{LM}}\prod_{\sigma=\{\uparrow,\downarrow\}}
        \det\left[\mathbb{I} + B_M^\sigma B_{M-1}^\sigma\cdots B_1^\sigma\right]
    \label{eq:boltwt}
\end{equation}
as the Boltzmann weight $\exp[-E(\{s_i(l)\})]$, allowing us to sample the important spin configurations $\{s_i(l)\}$ using MCMC and finally to calculate the observables of the original Hubbard model. However, at low temperatures and for larger values of the onsite interaction $U$, the auxiliary fields become highly correlated, increasing the autocorrelation time in the MCMC simulation and thus requiring longer simulations to obtain reliable numerical values of the observables. Motivated by this challenge in conventional MCMC, we investigate whether we can sample the auxiliary spin configurations using an autoregressive transformer model.
\begin{figure*}
    \centering
    \includegraphics[width=\linewidth]{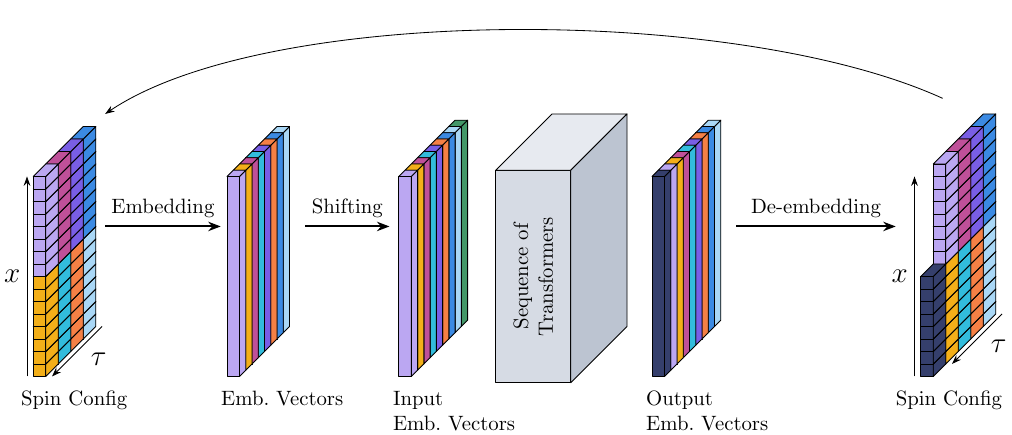}
    \caption{Schematic diagram of generating the spin configuration using the autoregressive transformer model for $L=16$ (the numerical results shown in the paper are for $L=8$). The rightmost green column in the ``Input Emb.\ Vectors'' represents the vector corresponding to the initial token. This initial token is required to generate the first spin patch.}
    \label{fig:autoregarch}
\end{figure*}

An autoregressive model can sample a spin configuration $\{s_i(l)\}$ by sampling the individual spins one by one. For example, the first spin $s_0(l=0)$ is sampled from a fixed probability distribution $P_{0,0}(s_0(0))$ and then the next spin $s_1(l=0)$ is generated based on a conditional probability $P_{1,0}(s_1(0) | s_0(0))$, and so on until the entire configuration is generated. We train the autoregressive model so that the probability of the generated configuration
\begin{equation}
    P(\{s_i(l)\}) = \prod_{i=0, l=0}^{L-1, M-1} P_{il}(s_i(l) | s_0(0), s_1(0), \ldots, s_{i-1}(l)),
\end{equation}
matches the Boltzmann probability distribution dictated by the expression in Eq.~(\ref{eq:boltwt}).
To make this generation process efficient, instead of sampling a single spin in each step, we sample a patch of eight consecutive spins on a 1D chain at a fixed imaginary time. Each of these generated patches of $8$ spins (a token) is first converted to a $d = 256$ dimensional embedding vector $e_\alpha$ and then, together with a learnable positional embedding $x_\alpha$, fed to the transformer blocks. The transformer block~\cite{vaswani2017attention} first converts each of these vectors $y_\alpha = e_\alpha + x_\alpha$ to three learned vectors $q_\alpha=W_Q y_\alpha$, $k_\alpha = W_K y_\alpha$, and $v_\alpha = W_V y_\alpha$, which are the $\alpha$-th columns of the matrices $Q, K$, and $V$, and then calculates the attention matrix
\begin{equation}
    A(Q, K, V) = V\, \text{softmax}\left(\frac{Q^TK}{\sqrt d} + \mathcal{M}\right)^T,
\end{equation}
where $\mathcal{M}$, also known as the `causal mask', is a strictly upper triangular matrix with all its nonzero elements equal to $-\infty$. The causal mask prevents the prediction of earlier tokens from depending on later tokens, thus enforcing the autoregressive structure in the transformer block. The different columns of this attention matrix are then fed to a single shared multilayer perceptron (MLP) block whose output is converted to a $256$ dimensional logit vector, the components of which correspond to the different 8-spin configurations. The logit vector is then converted to a probability distribution over the 256 different configurations, and an 8-spin configuration is chosen randomly with the corresponding probability and appended to the existing sequence of spin patches (see \figref{fig:autoregarch}). These steps are repeated until the spin patches cover the entire $L\times M$ spin configuration. We repeat this generation process to sample a number of spin configurations with the probability distribution dictated by the parameters of the transformers and the embedding layers. The advantage of the autoregressive generation process is that we not only have a sample of spin configurations but also the explicit probability $P(\{s_{i}(l)\})$ associated with each spin configuration $\{s_{i}(l)\}$. This allows us to calculate the entropy of the auxiliary spin system 
\begin{equation}
    S = -\sum_{\{s_i(l)\}}P(\{s_i(l)\})\ln P(\{s_i(l)\}) = -\langle\ln P(\{s_i(l)\})\rangle,
\end{equation}
and finally obtain the free energy of the system 
\begin{equation}\begin{split}
    F &= -\left\langle \ln\prod_{\sigma=\{\uparrow,\downarrow\}}
        \det\left[\mathbb{I} + B_M^\sigma \cdots B_1^\sigma\right]\right\rangle + \langle\ln P(\{s_i(l)\})\rangle + LM\ln2.
        \label{eq:f}
    \end{split}
\end{equation}

Because $F$ is minimized exactly when $P(\{s_i(l)\})$ equals the normalized
weight in Eq.~(\ref{eq:boltwt}), tuning the parameters of the autoregressive
model to minimize $F$ trains the network to reproduce the correct probability
distribution. However, $F$ in \eqnref{eq:f} is not an appropriate loss function if it is calculated by sampling. In that case, the first term becomes just a numerical value that is not tracked by automatic differentiation, so it contributes nothing to the gradient. To prevent this failure, we define a proxy for the free energy, also known as a surrogate loss,
\begin{equation}
    \mathcal{L} = \langle f(\{s_i(l)\})  \ln P(\{s_i(l)\})\rangle,
\end{equation}
where $f(\{s_i(l)\}) = - \ln\prod_{\sigma=\{\uparrow,\downarrow\}}
        \det\left[\mathbb{I} + B_M^\sigma \cdots B_1^\sigma\right]+ \ln P(\{s_i(l)\})$ is treated as a numerical value independent of the parameters of the network, and all the parameter dependence is shifted to the probability $P(\{s_i(l)\})$. This has the same gradient as the original free energy and avoids the fatal flaw of the numerically calculated free energy. We train the model by minimizing this surrogate loss function and obtain the samples and the corresponding desired probability distribution for the auxiliary spin configurations. For a given auxiliary spin configuration $\{s_i(l)\}$, the fermions are
noninteracting, and the equal-time single-particle Green's function is
\begin{equation}
    G^\sigma_{ij}(\{s_i(l)\}) = \langle c_{i\sigma} c_{j\sigma}^\dagger\rangle_{\{s_i(l)\}}
    = \left[\left( \mathbb{I} + B_M^\sigma B_{M-1}^\sigma \cdots B_1^\sigma \right)^{-1}\right]_{ij}.
    \label{eq:green}
\end{equation}
Any equal-time observable $O(\{s_i(l)\})$ discussed in this paper, such as the
density-density and spin-spin correlations, follows from
$G^\sigma(\{s_i(l)\})$ through Wick's theorem. Its physical expectation value is
the average of $O(\{s_i(l)\})$ over the normalized weight
$W(\{s_i(l)\})/\sum_{\{s_i(l)\}} W(\{s_i(l)\})$ of Eq.~(\ref{eq:boltwt}).
However, the configurations generated by the trained model are distributed
according to $P(\{s_i(l)\})$, which is close to, but not exactly equal to, this
weight. A plain average over the generated sample is therefore biased: it
over-counts the configurations that the model samples more often than they
should be and under-counts those that it samples less often. We remove this bias
by importance reweighting. For $N_s$ configurations $\{s_i(l)\}_n$ generated by
the model, we estimate
\begin{equation}
    \langle O \rangle \approx \frac{\sum_{n=1}^{N_s} w_n\, O(\{s_i(l)\}_n)}{\sum_{n=1}^{N_s} w_n},
    \qquad
    w_n = \frac{W(\{s_i(l)\}_n)}{P(\{s_i(l)\}_n)},
    \label{eq:reweight}
\end{equation}
which becomes exact as $N_s \to \infty$. Because the weights are normalized by
their sum, the unknown partition function $Z$ and the constant factor $2^{-LM}$
in $W$ drop out. Both $W$ and $P$ are available for each generated
configuration, since the autoregressive model provides the exact probability
$P(\{s_i(l)\})$ of every configuration it generates.

\section{Numerical Results} \label{sec:NumericalResults}
\begin{figure}[t]
    \centering
    \includegraphics[width=\linewidth]{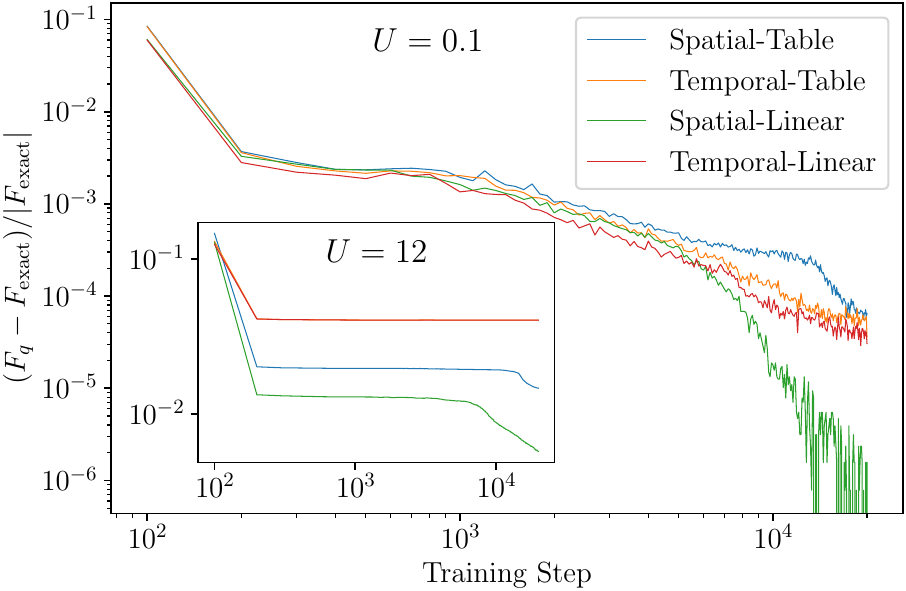}
    \caption{Benchmarking the training of the autoregressive model for two different tokenizations, spatial (8 spins along the spatial direction) or temporal (8 spins along the temporal direction), and two embeddings (linear or lookup table), for two extreme values of the interaction strength, $U = 0.1$ (main graph) and $U=12$ (inset), at $\beta = 8$.}
    \label{fig:benchmark}
\end{figure}

We first optimize the autoregressive transformer architecture by making different design choices and observing which of these choices minimizes the free energy best. We explore two options for the tokenization of spins: first, where the eight spins along the spatial direction are chosen as a single patch, and second, where we choose eight consecutive spins along the temporal direction. For the embedding, we also explore two options: one uses a lookup table, where each 8-spin configuration is associated with a unique one-hot vector and a linear layer then converts that one-hot vector into a $256$ dimensional vector; the other uses a linear embedding, where a linear layer directly maps an $8$-dimensional vector such as $(+1, -1, +1, +1, -1, +1, -1, -1)$ to a $256$ dimensional vector. The free energy evolution with training is compared among the four resulting choices for different values of the interaction strength $U$. We find that the patching along the \emph{spatial direction} along with \emph{linear embedding} is the optimal choice for all values of $U$ (see \figref{fig:benchmark}). This advantage is particularly prominent for large values of $U$. This ease of learning can be attributed to the freezing of the auxiliary spin configurations along the temporal direction for strong interactions, which makes it easier for the model to predict the next time slice, given the previous time slices. We also explore different design choices, such as the number of transformer blocks and the batch size, and find that four blocks with $512$ configurations per batch work best, at least for the $L=8$ Hubbard chain. Each transformer block contains an MLP layer with $1024$ hidden nodes that maps the $256$ dimensional vector to another $256$ dimensional vector. The numerical values of the observables are calculated with this optimal design choice. We also find it advisable to start training the model at smaller values of $U$, where learning the probability distribution is easier, and then reuse the trained model as the starting point for higher values of $U$ to avoid the collapse of the model to a single total-spin sector.
\begin{figure*}
    \centering
    \begin{minipage}[b]{0.48\textwidth}
    \includegraphics[width=\linewidth]{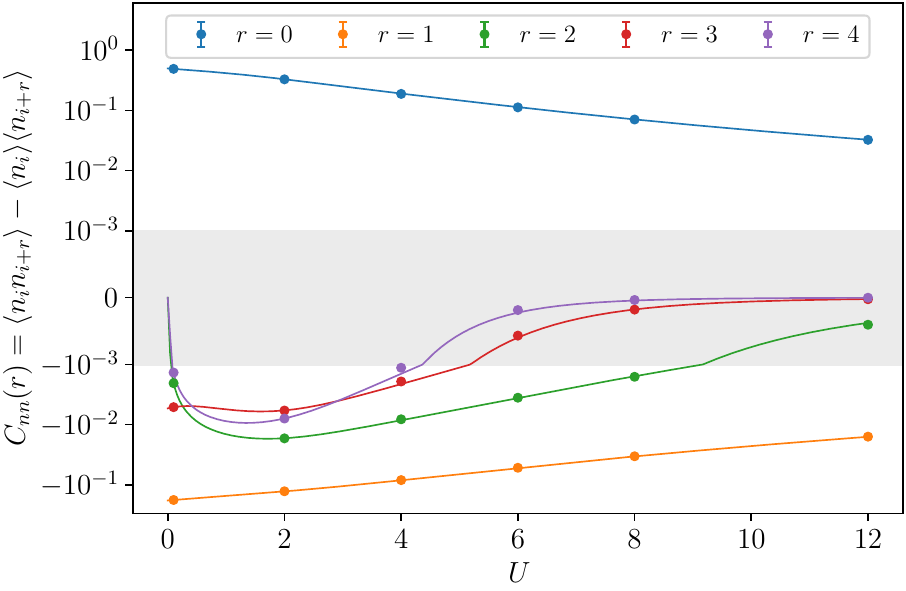}
    \centerline{(a)}
    \end{minipage}\hfill
    \begin{minipage}[b]{0.48\textwidth}
    \includegraphics[width=\linewidth]{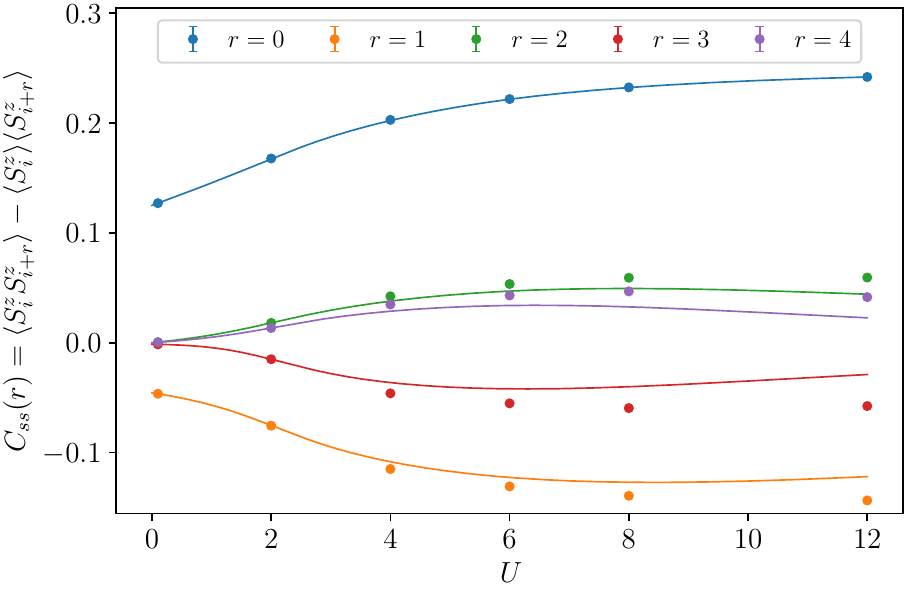}
    \centerline{(b)}
    \end{minipage}
    \caption{(a) Density-density correlation and (b) spin-spin correlation as a function of $U$ at $\beta = 8$. The solid lines denote the results calculated using exact diagonalization of the full Hamiltonian (all occupations). The data points denoted by markers are calculated using the trained autoregressive transformer model. The $y$ axis in graph (a) is on a symmetric log scale, where the shaded gray region is on a linear scale and the empty regions are on a $\log$ scale.}
    \label{fig:corrs}
\end{figure*}
\begin{figure}
    \centering
    \includegraphics[width=\linewidth]{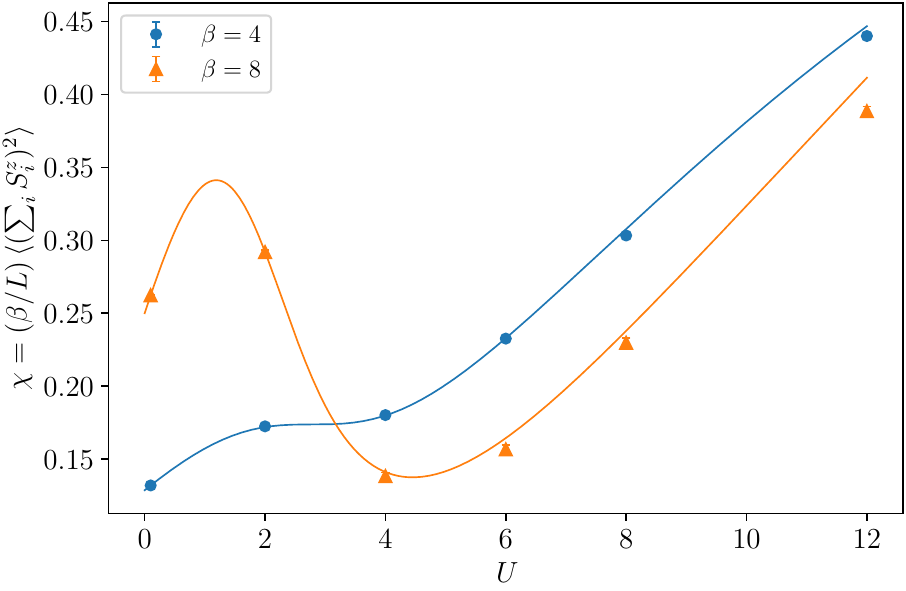}
    \caption{Magnetic susceptibility as a function of the interaction strength $U$ for inverse temperatures $\beta=4$ and $8$. The solid lines represent the exact diagonalization results and the circular or triangular markers represent the susceptibility calculated using the autoregressive model. The deviation between the two results at higher $U$ for $\beta = 8$ can be attributed to the Trotter error and imperfect learning.}
    \label{fig:magsusc}
\end{figure}

We calculate the density-density correlation, the spin-spin correlation (see \figref{fig:corrs}), and the magnetic susceptibility (see \figref{fig:magsusc}) at $\beta=8$ with $\Delta\tau=0.0625$ for different interaction strengths $U$ and compare them with the same observables calculated using exact diagonalization. We find an excellent match between these two results for all the observables we study. We find that obtaining the correct susceptibility requires more careful training since, as noted above, the model tends to collapse to a single spin sector, resulting in zero susceptibility. This happens because, during training, the model sometimes does not sample even a single spin configuration from other sectors if the batch size is not sufficiently large. We obtain the correct susceptibility by using the model trained for a lower value of $U$ as the starting point of the training for higher values of $U$.

\section{Summary and Outlook}
In this article, we have presented a transformer-based autoregressive model for sampling the auxiliary fields associated with the repulsive Hubbard model at half filling. We find that the spatial spin patching with linear embedding fed to an autoregressive model with transformer blocks is the optimal choice for free energy minimization. The density-density correlation, spin-spin correlation, and magnetic susceptibility agree excellently with the exact diagonalization results for small clusters. Our implementation in this work focuses on the conceptual aspects of using an autoregressive LLM-like approach to model probability distributions such as that of the equilibrium Hubbard model. An optimized and efficient implementation is one key direction to be pursued in making this approach competitive with traditional Monte Carlo methods~\cite{Scalettar1987, Beyl2018}. Another key direction is to explore the possibility of taming the sign problem in the doped Hubbard model.

\noindent
{\bf Acknowledgements:} HD acknowledges support from the Ministry of Education via a PMRF Grant. VBS and AM are supported by ANRF via a CRG.

\bibliography{ref}

\end{document}